\documentclass[twocolumn,twocolappendix]{AAS_temp/aastex7}

\usepackage{graphicx}
\usepackage{appendix}
\usepackage{bm}
\usepackage{booktabs}
\usepackage{threeparttable}
\usepackage{makecell}
\usepackage{multirow}
\usepackage{soul}
\usepackage{enumitem}
\usepackage{amsmath}
\usepackage[dvipsnames]{xcolor}
\usepackage[utf8]{inputenc}
\usepackage{xspace}

\shorttitle{CLF halo mass prediction}
\shortauthors{Zhou et al.}

\graphicspath{{./}{figure/}}

\begin{document}

\title{Inferring Halo Mass from Member Galaxies Using Conditional Luminosity Functions and Application to the Milky Way}

\author{Yanrui Zhou}
\affiliation{Department of Astronomy, School of Physics and Astronomy, Shanghai Jiao Tong University, Shanghai 200240, China\\}
\affiliation{State Key Laboratory of Dark Matter Physics, School of Physics and Astronomy, Shanghai Jiao Tong University, Shanghai 200240, China\\}
\email{123zyr@sjtu.edu.cn}

\author{Jiaxin Han}
\thanks{jiaxin.han@sjtu.edu.cn}
\affiliation{Department of Astronomy, School of Physics and Astronomy, Shanghai Jiao Tong University, Shanghai 200240, China\\}
\affiliation{State Key Laboratory of Dark Matter Physics, School of Physics and Astronomy, Shanghai Jiao Tong University, Shanghai 200240, China\\}
\email[]{jiaxin.han@sjtu.edu.cn}

\author{Wenting Wang}
\affiliation{Department of Astronomy, School of Physics and Astronomy, Shanghai Jiao Tong University, Shanghai 200240, China\\}
\affiliation{State Key Laboratory of Dark Matter Physics, School of Physics and Astronomy, Shanghai Jiao Tong University, Shanghai 200240, China\\}
\email{wenting.wang@sjtu.edu.cn}

\author{Xiaohu Yang}
\thanks{xyang@sjtu.edu.cn}
\affiliation{Department of Astronomy, School of Physics and Astronomy, Shanghai Jiao Tong University, Shanghai 200240, China\\}
\affiliation{State Key Laboratory of Dark Matter Physics, School of Physics and Astronomy, Shanghai Jiao Tong University, Shanghai 200240, China\\}
\email[]{xyang@sjtu.edu.cn}

\begin{abstract}
We present a hierarchical Bayesian framework for inferring the mass of individual dark matter halos directly from the luminosity distribution of their member galaxies. The approach relies on the conditional luminosity function (CLF), which provides an interpretable statistical description of the galaxy–halo connection. We explicitly parameterize the halo mass dependence of CLF parameters and calibrate these relations using hydrodynamical cosmological simulations.
Applying the method to the high-resolution TNG50 simulation at $z=0$, we calibrate the central and satellite CLFs across a population of halos to infer global hyperparameters. The calibrated model accurately recovers true halo masses on an independent test set.
We further apply the calibration to six Milky-Way-mass halos from the Auriga simulations and find that their true halo masses are consistently recovered.
Using the observed luminosities of the Milky Way (MW) and its bright satellites, we obtain a halo mass estimate of
$\log_{10}(M_{\rm 200m}/M_\odot)=12.06^{+0.11}_{-0.11}$. This result is both consistent with and complementary to recent dynamical mass estimates using satellite galaxies and halo stars. Combining these measurements yields a halo mass uncertainty of approximately $0.05$ dex. At the inferred halo mass, the CLF slightly underpredicts the abundance of the brightest satellites, reflecting the particular accretion history of the MW. Our results demonstrate that the CLF provides an interpretable, flexible, and modular framework for individual halo mass inference and offers a complementary route to conventional dynamical methods.

\end{abstract}



\section{Introduction}
Understanding the connection between galaxies and their host dark matter halos is critical to studies of both galaxy formation and cosmology. Dark matter halos form and grow hierarchically from the gravitational instability of initial density perturbations, while galaxies form and evolve within their gravitational potentials \citep{white&ree1978,Mo2010}. 
A wide range of empirical and theoretical approaches have been developed to characterize the galaxy--halo connection and its dependence on halo mass and assembly history \citep[see][for a review]{W&Tinker2018}.

Central galaxies, which typically reside near the centers of their host halos, are closely connected to halo properties, as reflected by the well-established relations between galaxy stellar mass or luminosity and halo mass \citep[e.g.][]{Behroozi2010,Guo2010,Leauthaud2012,Reddick2013}.  Satellite galaxies provide additional information about their host halos, since the properties of the satellite population are also statistically connected to the underlying halo population \citep[e.g.][]{Wang21,Tinker21}. Consequently, observables that incorporate the galaxy population beyond the central galaxy can provide useful information about halo mass. For example, the integrated stellar mass or luminosity of the galaxy population can serve as a useful proxy for halo mass \citep[e.g.][]{Han15,Wang21a,Tinker21}.

More generally, information carried by individual member galaxies can improve halo mass estimates beyond those based on the central galaxy alone~\citep[e.g.][]{More2012,Hearin2013,Shen2014,Lu2015,GoldenMarx2018, Wang21a,Zhou2022}. In particular, \citet{Zhou2022} systematically investigated the information content of different ranked member galaxies using machine learning models and showed that the improvement from adding satellites can be understood through the halo mass dependence of their stellar mass distributions. This suggests that the distribution of galaxy properties within a halo, rather than only an integrated quantity, contains additional information about halo mass. Such distributions are naturally described by the conditional luminosity function (CLF), or by the analogous conditional stellar mass function (CSMF).

The CLF was introduced by \citet[][hereafter Y03]{Yang2003} to describe the luminosity distribution of galaxies hosted by halos of a given mass. It can be regarded as a luminosity-based extension of the halo occupation distribution (HOD) model and provides a powerful tool for characterizing the galaxy-halo connection \citep{vdb2007}. The CLF model has since been widely applied to construct mock galaxy samples, constrain cosmological and galaxy--halo connection parameters, and study the evolution and environmental dependence of galaxy populations \citep{Yang2003,Yang2009,Yang2012,Cacciato2009,Mata2020}. By separately describing the central and satellite galaxy populations, the CLF provides an explicit probabilistic connection between the luminosity distribution of member galaxies and halo mass. This makes the CLF a natural probabilistic framework for extracting halo mass information from galaxy luminosities.

Despite this explicit connection between galaxy luminosities and halo mass, most applications of the CLF have focused on constraining the galaxy-halo connection statistically over populations of halos, rather than using the member galaxy luminosity distribution itself to infer the mass of an individual system.
More recently, the BASILISK framework has incorporated the CLF and satellite kinematics within a hierarchical Bayesian model, in which individual halo masses are treated as latent variables while the population-level galaxy--halo connection is constrained simultaneously \citep{BASILISKIvdb2019,BASILISKII,BasiliskIII}. These approaches provide powerful and self-consistent constraints by combining galaxy occupation information with the projected phase-space distribution of satellites, but consequently require kinematic information and assumptions about the dynamical distribution of the satellite population.
An open and complementary question is whether the luminosity information itself, when modeled through a statistically calibrated CLF framework, is sufficient to infer the mass of an individual halo without invoking satellite dynamics. This is particularly relevant for systems where detailed kinematic information is sparse or unavailable, while photometric information for member galaxies is more readily accessible. 
Modern machine learning methods provide one possible route for mapping member-galaxy properties to halo mass and can achieve high predictive accuracy \citep{Calderon2019,Yan2020,Zhou2022,Ho2023,Zhong2026}. However, such mappings usually represent highly nonlinear and opaque relationships that limit physical interpretability \citep{Baron2019,Huertas2023}.
By contrast, a CLF-based approach directly models the probability distribution of galaxy luminosities at fixed halo mass. It therefore provides an interpretable framework for assessing the halo mass information contained in the galaxy luminosity distribution alone.

A particularly important application of individual halo mass inference is the mass of the Milky Way (MW), which is central to interpreting satellite-based tests of $\Lambda$CDM. In this framework, satellite galaxies inhabit subhalos assembled through the growth of the host halo. Their abundance and internal structure therefore connect the observable galaxy population to the underlying dark matter distribution \citep[see][for a review]{BullockBoylanKolchin2017}. Early comparisons found many more simulated subhalos than known MW satellites, motivating the missing-satellites problem \citep{Klypin1999}. Comparisons with the internal kinematics of bright MW dwarfs exposed a related problem. Many of the most massive simulated subhalos were too dense to host those dwarfs, a discrepancy known as too big to fail \citep{BoylanKolchin2011}. These comparisons have made the MW satellite population an important testing ground for galaxy formation and the nature of dark matter. In particular, the observed satellite abundance limits how strongly alternatives to cold dark matter can suppress the formation of low-mass halos \citep{Kennedy2014,Newton2021}.

A crucial step in these tests is to establish the satellite population expected for a halo of the MW's mass. More massive halos generally host more satellites, but substantial scatter remains at fixed mass \citep{Engler2021}. Both the host mass and this scatter matter when assessing whether the MW is unusual compared with other satellite systems \citep{Wang21,Mao2024}. They also affect the significance of apparent discrepancies with model predictions. For example, \citet{Wang2012} showed that a lower MW mass could account for the scarcity of massive satellites within $\Lambda$CDM. Conversely, a higher host mass allows stronger suppression of substructure while retaining enough satellites to match the observations, weakening warm dark matter constraints \citep{Kennedy2014}.

Interpreting such comparisons therefore requires a reliable MW mass constraint. This is commonly obtained from dynamical tracers such as satellites, stellar streams, and halo stars \citep{Wang2020}. These methods probe the Galactic potential through tracer motions, with uncertainties associated with their dynamical assumptions and the available phase-space information \citep[e.g.,][]{Watkins2010,Gibbons2014,Erkal2020,Fritz2020,Han2020IAU,Deason2021}. Combining different tracers and methods helps to assess their consistency and improve the mass constraints \citep{DESI_MWKP}.

The dependence of satellite populations on host mass also provides a complementary route to this constraint. Within a specified cosmological and galaxy-formation model, the observed satellite distribution can be used to infer the MW halo mass itself. This reverses the usual comparison between an observed population and predictions at an externally adopted mass. The possibility has been demonstrated using the satellite luminosity function \citep{Starkenburg2013} and the abundance of satellites with different internal circular velocities \citep{Cautun2014}. A calibrated CLF makes this inference explicit by assigning a likelihood to the observed galaxy luminosities at each halo mass. Comparing the resulting mass constraint with dynamical estimates then tests whether the same halo can account for both the galaxy population and its dynamics. This provides a way to assess the role of host mass before attributing a satellite discrepancy to a failure of $\Lambda$CDM.

In this work, we develop a Bayesian framework to infer the mass of individual dark matter halos directly from the luminosity distribution of their member galaxies. Our primary goal is to determine how much halo mass information can be extracted from galaxy luminosities alone within an interpretable CLF framework. We calibrate the model using TNG50. As a proof-of-concept, we assess its performance on Auriga, and apply it to the MW using the global central galaxy luminosity and the luminosities of its bright satellites. We further examine the complementarity of the luminosity-based constraint with the satellite dynamical measurement of \citet{Lizhaozhou2020}.

The paper is organized as follows. Section~\ref{sec:framework} introduces the CLF framework and the parameterization of the CLF parameters as functions of halo mass. Section~\ref{sec:mock cal} describes the calibration of the model on TNG50. Section~\ref{sec:mock inference} presents the inverse halo mass inference and validates its performance on the held-out TNG50 test sample.
Section~\ref{sec:application} first tests the calibrated model on Milky-Way-like halos from the Auriga simulations and then applies it to the observed MW, including a comparison and joint constraint with previous dynamical measurements.
We summarize and discuss our main conclusions in Section~\ref{sec:summary}.

\section{CLF Model Framework}
\label{sec:framework}

\begin{figure}
\centering
\includegraphics[width=0.7\columnwidth]{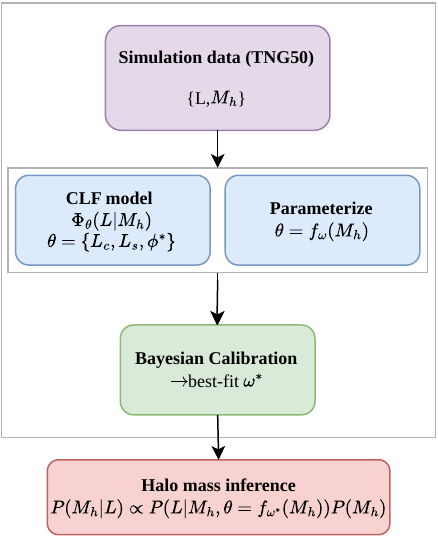}
  \caption{Workflow of the hierarchical CLF-based halo mass inference framework. The CLF is parameterized through its mass-dependent parameters and calibrated using simulated halo-galaxy samples from TNG50. We use the posterior medians of the calibrated hyperparameters to infer halo masses from observed galaxy luminosities.}
  \label{fig:flowchart}
\end{figure}

In this work, we develop a hierarchical Bayesian framework to infer the mass of individual dark matter halos from the luminosity distribution of their member galaxies, based on the conditional luminosity function (CLF).
The overall workflow is illustrated in Figure~\ref{fig:flowchart}.
Using simulated halos from TNG50 as the fiducial calibration set, we model the CLFs of central and satellite galaxies by expressing the characteristic luminosities and satellite normalization, $\boldsymbol{\theta}=\{L_c, L_s^*, \phi_s^{*}\}$, as functions of halo mass. The central scatter $\sigma_c$ and satellite faint-end slope $\alpha_s$ are treated as additional mass-independent free parameters. The mass-dependent relations and mass-independent parameters are described by a set of global hyperparameters $\boldsymbol{\omega}$, which are calibrated through Bayesian inference using the simulated halo–galaxy sample.
Once calibrated, the resulting relations define a probabilistic mapping between galaxy luminosity distributions and halo mass.
For a new system with observed galaxy luminosities, the framework computes the posterior probability distribution of the halo mass, $P(M_h|\bm{L})$, enabling a direct and interpretable inference of halo mass from photometric observables alone.

\subsection{Conditional Luminosity Functions}

Following Y03, we decompose the total CLF of galaxies in a halo of mass $M_h$ into contributions from central and satellite galaxies:
\begin{equation}
  \mathrm{\Phi}(L|M_h)= 
  \mathrm{\Phi_{c}}(L|M_h)+
  \mathrm{\Phi_{s}}(L|M_h),
  \label{eq:total_csmf}
\end{equation}
where $\Phi(L|M_h)\equiv dN/d\log L$. 
We assume that each halo hosts one central galaxy, whose luminosity is drawn independently from the central CLF at fixed halo mass. 
The central CLF is modeled as a log-normal distribution in $\log L$, 
\begin{equation}
  \mathrm{\Phi_{c}}(L|M_h)= 
  \frac{1}{\sqrt{2\pi} \sigma_c} \mathrm{exp}\left[-\frac{(\log L-\log L_c)^2}{2\sigma_c^2}\right],
  \label{eq:cen_csmf}
\end{equation}
where $L_c$ is the characteristic central luminosity and $\sigma_c$ denotes the intrinsic scatter. We assume $\sigma_c$ to be independent of halo mass, but treat its value as a free hyperparameter in the Bayesian calibration.

The satellite galaxies follow a modified \citet{Schechter1976} function:
\begin{equation}
  \mathrm{\Phi_{s}}(L|M_h)= \phi_s^{*}
  \left(\frac{L}{L_s^*}\right)^{\alpha_s+1} \mathrm{exp}\left[-\left(\frac{L}{L_s^*}\right)^2\right],
  \label{eq:sat_csmf}
\end{equation}
where $L_s^*$ denotes the characteristic luminosity, $\alpha_s$ controls the faint-end slope, and $\phi_s^{*}$ determines the overall normalization. We assume the faint-end slope $\alpha_s$ to be independent of halo mass and infer it as a free hyperparameter.

The expected number of satellites brighter than a luminosity threshold $L_{\rm min}$ is obtained by integrating the satellite CLF,
\begin{align}
N_s &= \int_{L_{\rm min}}^{\infty}
\Phi_s(L|M_h)\,d\log L \nonumber\\
&= \frac{\phi_s^*}{2\ln 10}
\Gamma\left(\frac{\alpha_s+1}{2},\left(\frac{L_{\rm min}}{L_s^*}\right)^2\right),
\label{eq:N_s}
\end{align}
where $\Gamma$ is the upper incomplete gamma function.

For a calibration sample of halos with observed central luminosities $\{L_{{\rm cen},i}\}$, the negative log-likelihood of the central component is
\begin{align}
  -\ln {\cal L}_c(\bm{L}_{\rm cen}|\boldsymbol{\theta}_c)
  =&-\ln \prod_{i=1}^{N_h}\Phi_c(L_i|M_{h,i}) \nonumber\\
  =& N_h\ln(\sqrt{2\pi}\sigma_c) \nonumber\\
  &+\sum_{i=1}^{N_h}\frac{(\log L_i-\log L_{c,i})^2}{2\sigma_c^2},
  \label{eq:cen_likelihood}
\end{align}
where $\boldsymbol{\theta}_c=\{\log L_c,\sigma_c\}$ for the central component. The mean central luminosity $\log L_c=\log L_c(M_h)$ follows the mass-dependent relation described below, while $\sigma_c$ is assumed to be independent of halo mass and is inferred as a global free hyperparameter. 

For satellite galaxies, the CLF encodes both the luminosity distribution and the expected satellite abundance at fixed halo mass.
We therefore adopt an extended likelihood formalism, in which the observed satellite count $k$ is assumed to follow a Poisson distribution with mean $N_s$, while individual satellite luminosities are drawn from the normalized satellite CLF. The negative log-likelihood is given by
\begin{align}
  -\ln{\cal L}_s(\bm{L_{\rm sat}}|\boldsymbol{\theta_s}) =&
  -\sum_{i=1}^{k}\ln\ \mathrm{\Phi_{s}}(L_i|M_h)+N_s+\ln k!,
\label{eq:neg_extend_sat_likelihood}
\end{align}

where the constant term $\ln k!$ is omitted from the parameter inference. Since the calibration sample is restricted to halos hosting at least one satellite above the luminosity threshold, the satellite-count likelihood is evaluated as a zero-truncated Poisson distribution. In practice, the Poisson count likelihood is divided by the
normalization factor $1-\exp(-N_s)$. This correction only reflects the sample selection condition and does not otherwise modify the CLF form. 
The parameter set for satellites is $\boldsymbol{\theta_s}\ = \{L_s^*,\alpha_s,\phi_s^{*}\}$. 
The characteristic luminosity $\log L_s^*$ is treated as a halo-level latent variable governed by a mass-dependent mean relation and intrinsic scatter, while $\phi_s^*$ varies deterministically with halo mass. 
The faint-end slope $\alpha_s$ is assumed to be independent of halo mass and is inferred as a global free hyperparameter.



\subsection{Characterization of CLF parameters}
\label{sec:parameterization}

To enable interpolation across the full halo population and facilitate inverse inference, the mass-dependent CLF parameters $L_c$, $L_s^*$, and $\phi_s^*$ are expressed as smooth functions of halo mass. The remaining parameters, $\sigma_c$ and $\alpha_s$, are treated as mass-independent free hyperparameters.
These parameterizations are intended to represent flexible empirical mappings that capture the dominant mass dependence while remaining identifiable in a Bayesian inversion framework. 
For central galaxies, the mean logarithmic luminosity is expressed by a double power-law relation commonly adopted in CLF models \citep[e.g.][]{Cacciato2009,Reddick2013}:
\begin{align}
  \log(L_c) &= \log(L_0) + g_1\log\left(\tfrac{M_h}{M_1}\right) \nonumber\\
  &\quad + (g_2-g_1)\log\left(1+\tfrac{M_h}{M_1}\right),
  \label{eq:Mc_expression}
\end{align}
where $\log(L_0)$ sets the overall normalization, $\log(M_1)$ the characteristic mass, and $(g_1,g_2)$ control the low- and high-mass slopes. 

For satellite galaxies, we adopt the parameterizations of the satellite normalization and characteristic satellite luminosity from \citet{Reddick2013}. The satellite abundance normalization is modeled as a power law of halo mass:
\begin{equation}
  \phi_s^{*} =\left(\frac{{M_h}}{M_\phi}\right)^A ,
  \label{eq:phi_expression}
\end{equation}
where $M_\phi$ and $A$ describe the mass scaling and power-law slope of the mass dependence of the satellite number.
We describe the mass dependence of the characteristic satellite luminosity through its mean relation in logarithmic space, $\log\bar L_s^*(M_h)$, parameterized as
\begin{equation}
\log\bar L_s^*(M_h)=\log L_{s,0}^*+f\log\left(\frac{M_h}{M_h+M_{s,1}}\right),
\label{eq:Ms_expression1}
\end{equation}
where $L_{s,0}^*$ and $M_{s,1}$ represent the normalization and transition mass scale, and $f$ governs the slope of the luminosity–mass relation.

While the determination of the characteristic satellite luminosity $L_s^*$ is inherently uncertain, substantial scatter exists in the relation between $L_s^*$ and halo mass, especially toward the low-mass end. This scatter is a major source of uncertainty in CLF-based halo mass inference. To account for this, we treat $\log L_s^*$ as a stochastic variable drawn from a Gaussian distribution centered on the mean relation of Equation~\ref{eq:Ms_expression1}:
\begin{equation}
\log L_s^*|M_h\sim\mathcal{N}\left(\log\bar L_s^*(M_h),\sigma_s^2(M_h)\right).
\label{eq:Ms_scatter}
\end{equation}
The dispersion $\sigma_s$ is allowed to vary with halo mass, capturing the empirical trend of increasing scatter at lower mass:
\begin{equation}
\sigma_s(M_h) = \exp\left[p-q\left(\log M_h-\log M_{\rm piv}\right)\right],
\label{eq:Ls_error}
\end{equation}
where $p$ and $q$ describe the overall amplitude and slope of the scatter-mass relation, and $M_{\rm piv}$ is a fixed pivot mass with $\log_{10}(M_{\rm piv}/M_\odot)=12$. This treatment allows intrinsic variability in $L_s^*$ to be propagated into both the Bayesian calibration and the subsequent halo mass inference. Neglecting this source of uncertainty may lead to artificially tight mass constraints.

These parameterization forms are flexible yet concise, and have been shown to effectively capture mass trends in both simulations and observations \citep{Reddick2013,Yang2012,Cacciato2009,More2012}. Their suitability for our TNG50 data is demonstrated in Figure~\ref{fig:CLF param-hm relation}, which displays the trends of CLF parameters as a function of halo mass.
Table~\ref{tab:params} lists all hyperparameters, their interpretations, and the posterior medians.


\section{Calibration on TNG50}
\label{sec:mock cal}
The above parameterizations define a hierarchical Bayesian model in which the CLF parameters of individual halos are treated as latent variables governed by a shared set of global hyperparameters 
 $\boldsymbol{\omega}=\{\log L_0,\log M_1,g_1,g_2,\allowbreak\log L_{s,0}^*,\sigma_c,\log M_{s,1},f,\allowbreak\log M_{\phi},A,p,q,\alpha_s\}$.
All halos in the calibration sample jointly constrain the same mass-dependent relations $f_{\boldsymbol{\omega}}(M_h)$, allowing the posterior distribution of $\boldsymbol{\omega}$ to capture population-level scaling relations.

\subsection{TNG50 samples}
To calibrate the relationship between halo mass and the parameters of the conditional luminosity function, we employ data from the TNG50-1 simulation \citep[hereafter TNG50]{Nelson2019_TNG50,Pillepich2019_TNG50} from the IllustrisTNG project\footnote{\url{https://www.tng-project.org/}}  ~\citep[]{Naiman2018_TNG,Springel2018_TNG,Pillepich2018_TNG,Nelson2018_TNG,Marinacci2018_TNG}, a suite of state-of-the-art magnetohydrodynamical cosmological simulations. 
TNG50 is the highest-resolution run in the IllustrisTNG suite, with a mean baryonic mass resolution of $\sim8\times 10^4 \rm M_\odot $ within a volume of $\sim(50\mathrm{~cMpc})^3$, allowing us to probe the low-mass satellite population.
TNG follows the $\Lambda$CDM cosmology adopting parameters from the Planck observations~\citep[]{Planck2016}, with $\Omega_\Lambda=0.6911$, $\Omega_m=0.3089$, $\Omega_b=0.0486$, $\sigma_8=0.8159$ and $h=0.6774$. Our analyses focus on samples at redshift $z = 0$. 

The halo mass $M_h$ is defined as $M_{\rm 200m}$, the total mass in a sphere around the halo center with a mean enclosed density equal to 200 times the mean density of the universe. Within each halo, the brightest galaxy is identified as the central galaxy, while all other galaxies located within the virial radius, $R_{\rm 200m}$, are classified as satellites.

To ensure reliable sampling of the luminosity function, we convert absolute $V$-band magnitudes to luminosities and impose a luminosity threshold of $L \gtrsim 10^{5}\,{\rm L_\odot}$. This threshold is motivated by the resolution limit of TNG50 and by the 
requirement that the satellite population is statistically complete above this limit. The adopted luminosity cut defines the effective lower integration limit $L_{\rm min}$ of the CLF in our model and represents a controlled selection function in the simulated data. We further require that each halo hosts at least one satellite galaxy above this luminosity threshold. 
In addition, we apply a minimum halo mass cut of 
$M_h \gtrsim 10^{11}\,{\rm M_\odot}$, determined by inspecting the halo mass function and identifying the mass scale above which the halo population is complete. This ensures that the inferred CLF parameters are not affected by resolution-driven incompleteness at the low-mass end.

After applying these selection criteria, we obtain a sample of 1745 halos, which is then divided into training and test sets with an 8:2 ratio.  
This split is used to validate the performance of the inference framework. The training set is employed to calibrate hyperparameters that describe the mass dependence of CLF parameters, while the test set serves for validation and performance assessment. This separation ensures that the capability of model predictions is evaluated on halos not used during the calibration, thereby providing an unbiased assessment of the generalization ability. 
\subsection{Bayesian Calibration Procedure}
The central and satellite CLF components are fitted independently, and the calibration is implemented using the probabilistic programming framework \texttt{PyMC}, which provides a modular and transparent way to construct hierarchical Bayesian models.
The posterior distribution of all hyperparameters is obtained through the No-U-Turn Sampler (NUTS), a gradient-based Hamiltonian Monte Carlo algorithm implemented in \texttt{PyMC}. We run eight independent chains with 5000 draws each, discarding the first 2000 samples as burn-in.
Convergence is assessed using the Gelman–Rubin statistic and effective sample sizes.


Random-walk Metropolis--Hastings samplers \citep{Metropolis1953,Hastings1970} can explore high-dimensional parameter spaces inefficiently. Manual tuning of the proposal distribution to achieve efficient sampling is also time-consuming and challenging.
The Hamiltonian Monte Carlo (HMC) method alleviates this problem by generating proposals through Hamiltonian dynamics.
This enables the sampler to move along extended trajectories in regions of high probability density, thereby greatly improving sampling efficiency. However, standard HMC still requires manual adjustment of both the integration step size and the trajectory length, which can be computationally inefficient and challenging to tune for complex models.

NUTS automatically tunes its step size and trajectory length based on the local geometry of the posterior, avoiding the need for manual proposal tuning.
By efficiently following the gradient information of the log-posterior, NUTS can explore complex, highly correlated parameter spaces with much higher effective sample efficiency than traditional random-walk samplers.
These features make NUTS particularly suitable for the hierarchical Bayesian calibration employed in this study.

\subsection{Posterior of hyperparameters and calibrated CLF}

\begin{figure}
  \centering
  \includegraphics[width=0.98\columnwidth]{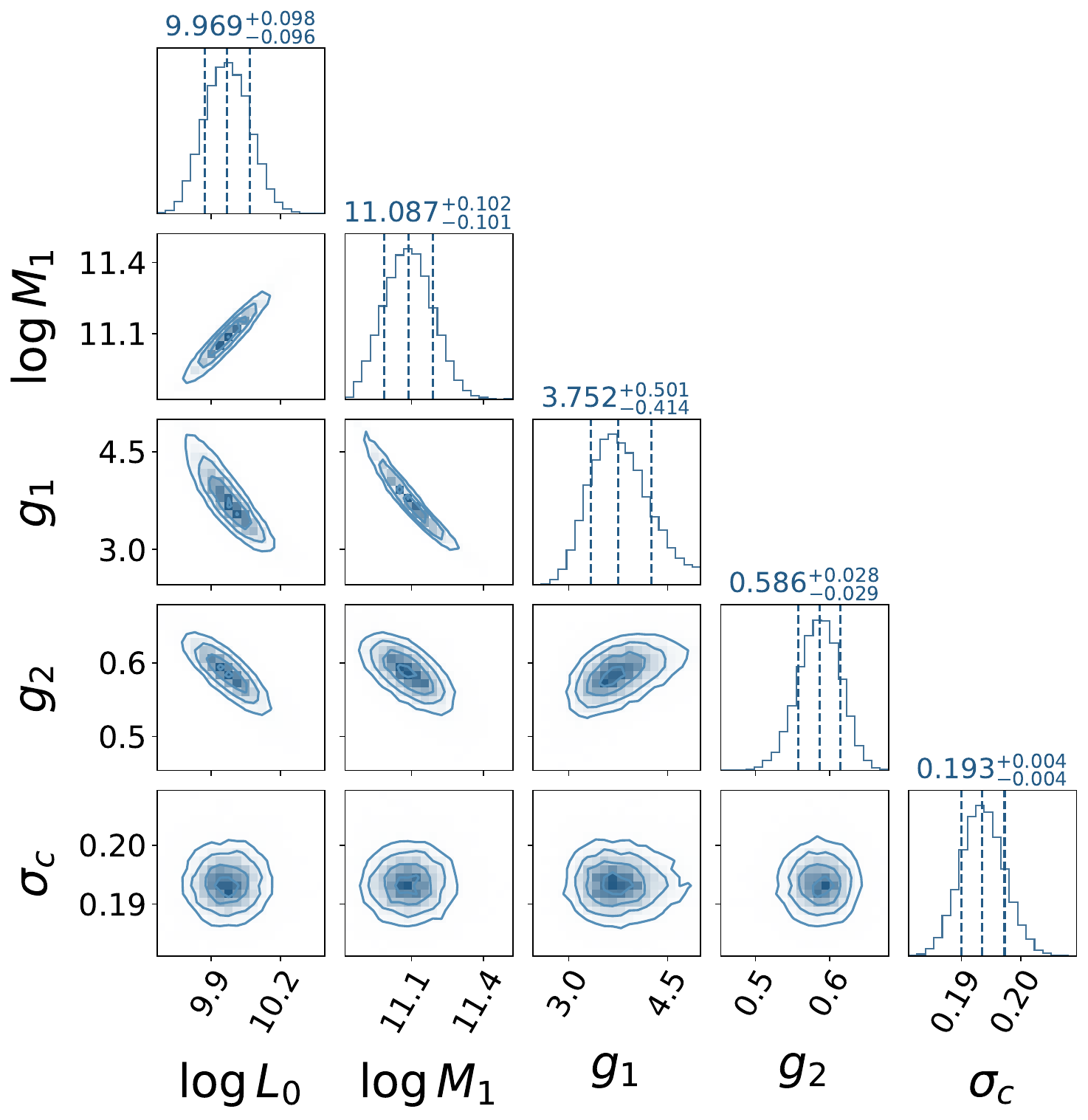}
  \caption{Posterior distributions of the central-CLF hyperparameters calibrated from the TNG50 training sample. The parameters $\log L_0$, $\log M_1$, $g_1$, and $g_2$ describe the halo mass dependence of the mean central luminosity, while $\sigma_c$ is the mass-independent intrinsic scatter and is inferred simultaneously as a free hyperparameter. The diagonal panels show the marginalized one-dimensional posteriors, while the off-diagonal panels show the corresponding joint posterior distributions. Contours show the Gaussian-equivalent $0.5\sigma$, $1\sigma$, $1.5\sigma$ and $2\sigma$ levels in two dimensions.}
  \label{fig:cen posterior}
\end{figure}

\begin{figure}
  \centering
  \includegraphics[width=0.98\columnwidth]{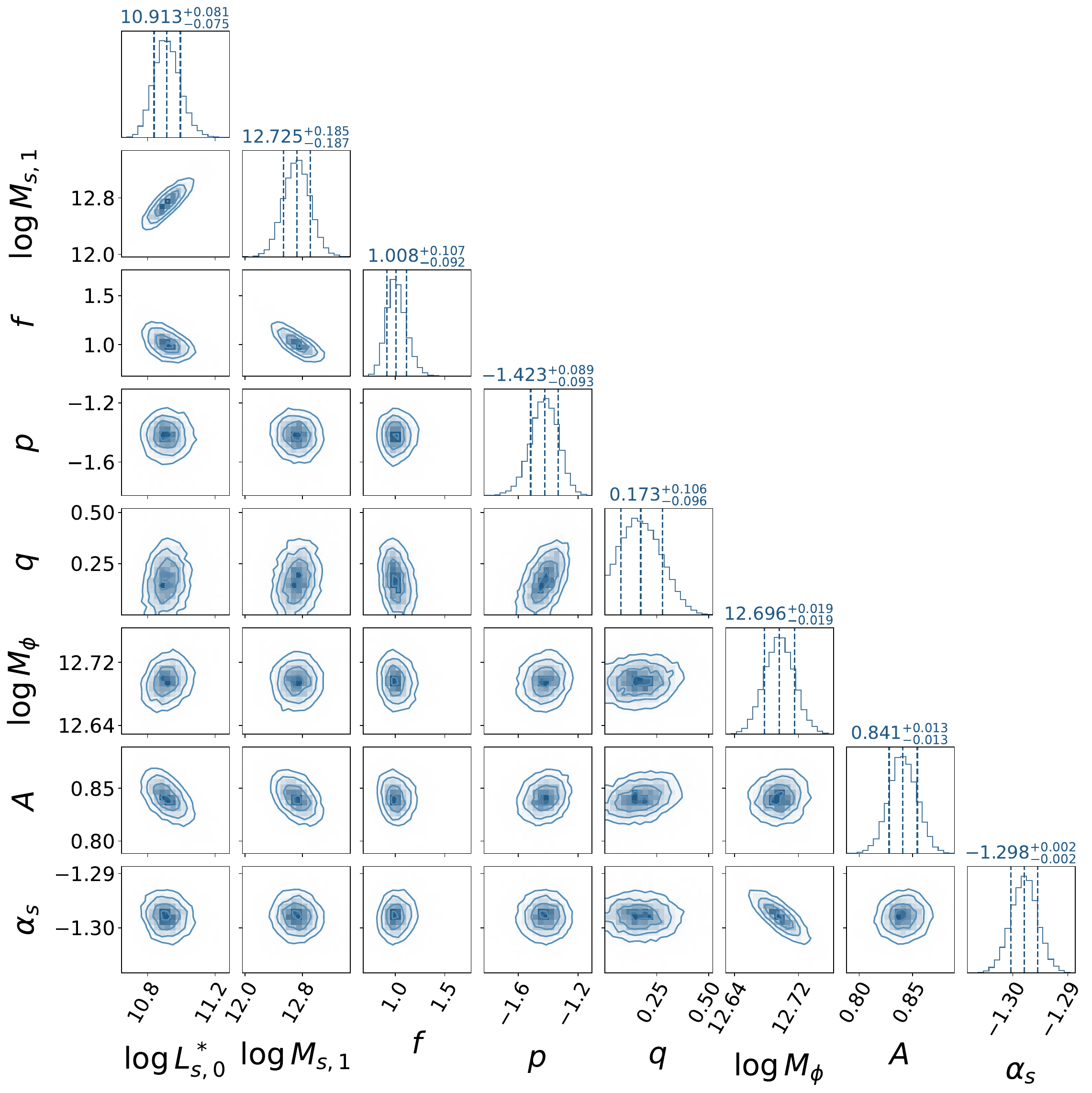}
  \caption{Same as Figure~\ref{fig:cen posterior}, but for the satellite-CLF hyperparameters. The parameters $\log L_{s,0}^*$, $\log M_{s,1}$, and $f$ describe the characteristic satellite-luminosity relation; $\log M_\phi$ and $A$ describe the satellite-abundance normalization; $p$ and $q$ characterize the mass-dependent scatter in $\log L_s^*$; and the faint-end slope $\alpha_s$ is treated as a mass-independent free hyperparameter.}
  \label{fig:sat posterior}
\end{figure}

The posterior distributions of the calibrated hyperparameters obtained from the training sample are shown in Figures~\ref{fig:cen posterior} and \ref{fig:sat posterior} for the central and satellite components, respectively.
Overall, the posterior distributions are well localized and show no evidence for significant multimodality.
Several parameter correlations are present, as expected from the structure of the adopted parameterizations.
In particular, normalization scale and slope turnover degeneracies are visible in both the central and satellite components, reflecting the compensatory roles of these parameters over the finite halo mass range covered by the calibration sample.
The mass-independent parameters $\sigma_c$ and $\alpha_s$ are also well constrained by the simulated galaxy population.

\begin{table*}
    \centering
    \caption{Calibrated global hyperparameters of the CLF model. The quoted values correspond to the posterior medians, with the 16th--84th percentile intervals. Logarithmic luminosity and halo mass parameters are expressed in $\log_{10}(L/L_\odot)$ and $\log_{10}(M/M_\odot)$, respectively.}
    \label{tab:params}
    \begin{tabular}{@{}lcccc@{}}
        \toprule
        & Parameter & Brief description & Posterior median & 68\% interval \\
        \midrule

\multirow{5}{2cm}{Central CLF}
        & $\log L_0$ & Normalization of central luminosity relation & 9.97 & [9.87, 10.07] \\
        & $\log M_1$ & Characteristic halo mass & 11.09 & [10.99, 11.19] \\
        & $g_1$ & Low-mass slope & 3.75 & [3.34, 4.25] \\
        & $g_2$ & High-mass slope & 0.59 & [0.56, 0.62] \\
        & $\sigma_c$ & Intrinsic scatter of central luminosity & 0.19 & -- \\
        \midrule

\multirow{8}{2cm}{Satellite CLF}
        & $\log L_{s,0}^*$ & Normalization of satellite luminosity relation & 10.91 & [10.84, 10.99] \\
        & $\log M_{s,1}$ & Transition mass scale of the $L_s^*$ relation & 12.73 & [12.54, 12.91] \\
        & $f$ & Low-mass slope of the $L_s^*$ relation & 1.01 & [0.92, 1.12] \\
        & $\log M_\phi$ & Characteristic mass scale of satellite normalization & 12.70 & [12.68, 12.72] \\
        & $A$ & halo mass slope of satellite abundance & 0.84 & [0.83, 0.85] \\
        & $p$ & Amplitude parameter of the $\sigma_s$ relation & -1.42 & [-1.51, -1.33] \\
        & $q$ & Mass dependence of the $\sigma_s$ relation & 0.17 & [0.07, 0.28] \\
        & $\alpha_s$ & Faint-end slope of the satellite CLF & -1.30 & -- \\
        \bottomrule
    \end{tabular}
\end{table*}

\begin{figure*}
  \centering
  \includegraphics[width=0.6\columnwidth]{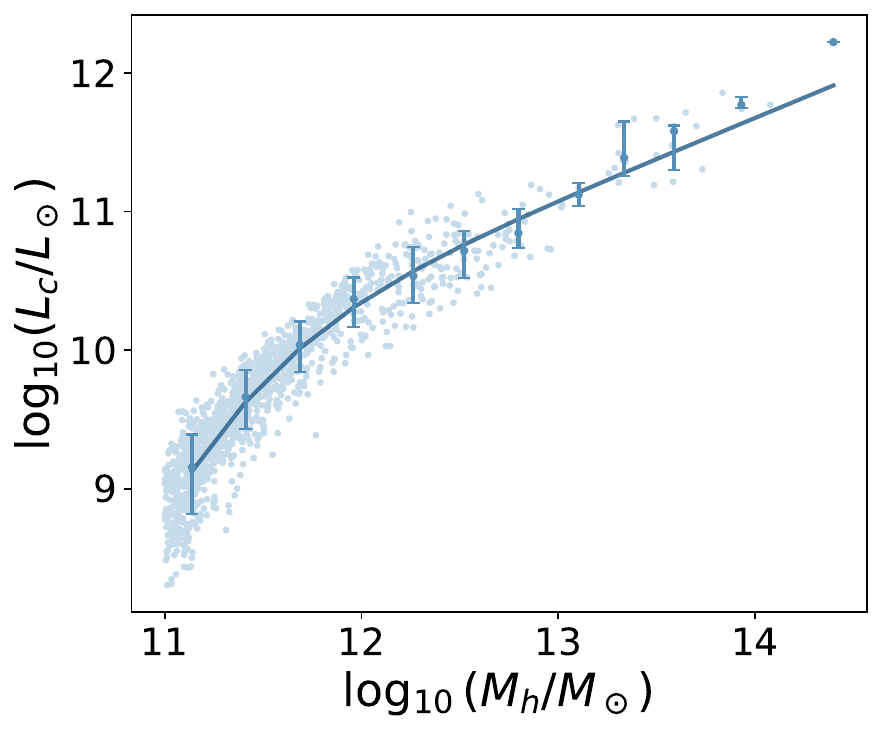}
  \includegraphics[width=0.6\columnwidth]{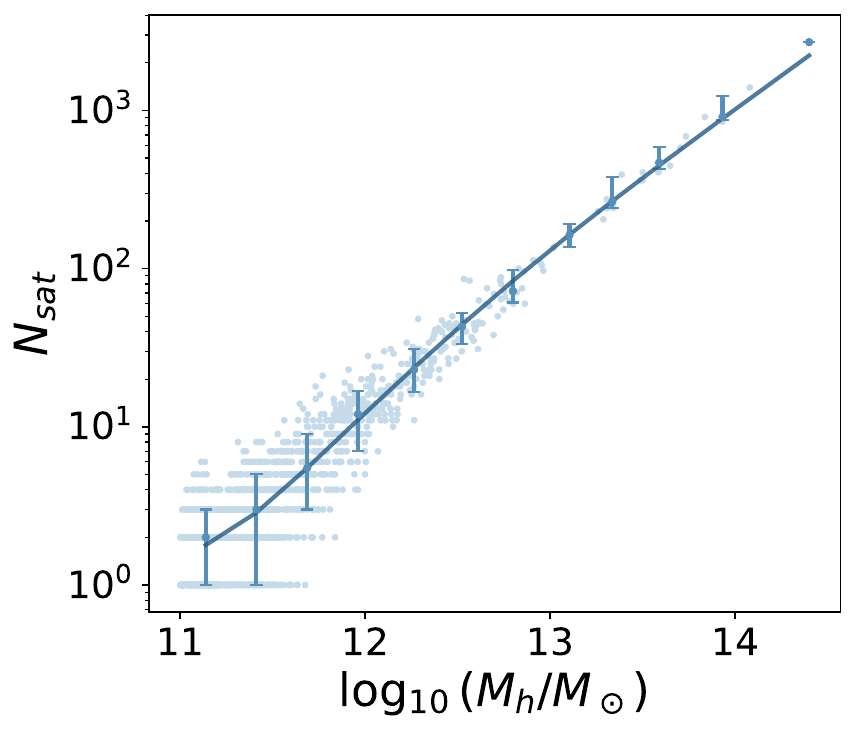}
  \includegraphics[width=0.6\columnwidth]{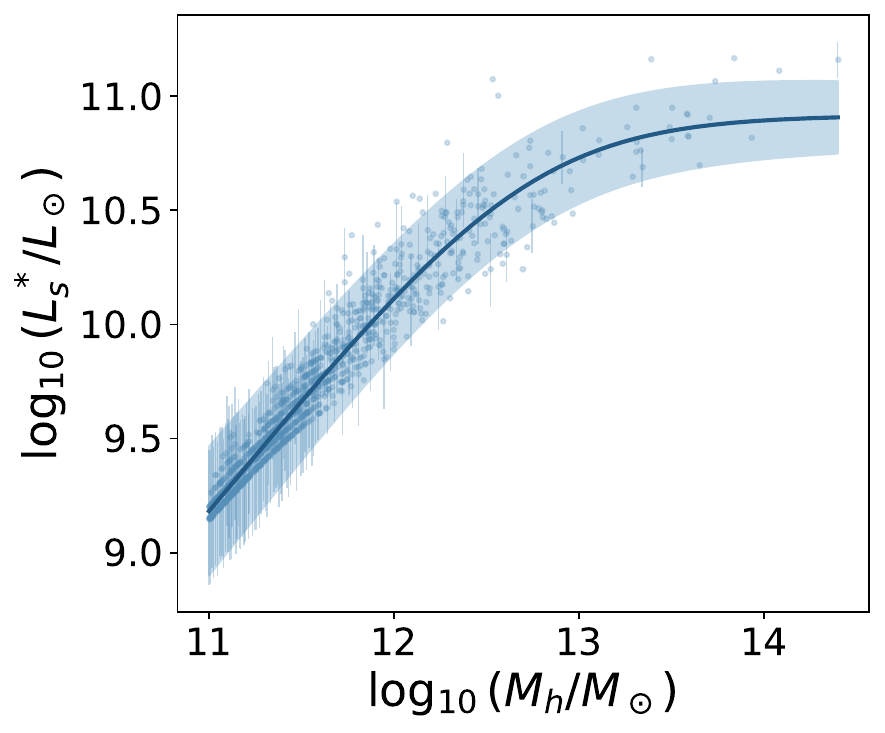}
  \caption{Recovered halo mass trends of the central luminosity $L_c$, the satellite abundance $N_{\rm sat}$, and the characteristic satellite luminosity $L_s^*$ in the TNG50 calibration sample. Background points in the left and middle panels represent the corresponding quantities measured directly for individual halos in the simulation. Symbols and error bars indicate the median and 16th–84th percentiles in halo mass bins. The solid curves indicate the calibrated best-fit relations. In the right panel, faint points indicate medians of the latent $\log_{10}L_s^*$. For clarity, thin error bars show the 16th–84th percentile posterior intervals for only 100 halos selected at approximately uniform intervals in halo mass rank. The solid curve shows the calibrated best-fit relation, and the shaded band denotes the inferred mass-dependent scatter.}
  \label{fig:CLF param-hm relation}
\end{figure*}

Using the posterior medians of the calibrated hyperparameters, we reconstruct the mass-dependent relations of the central luminosity, satellite abundance, and characteristic satellite luminosity, as illustrated in Figure~\ref{fig:CLF param-hm relation}.
The recovered relations closely trace the true trends measured directly from the simulation, confirming that the calibrated relations capture the CLF parameter–halo mass dependence well.

\begin{figure*}
  \centering
  \includegraphics[width=1.8\columnwidth]{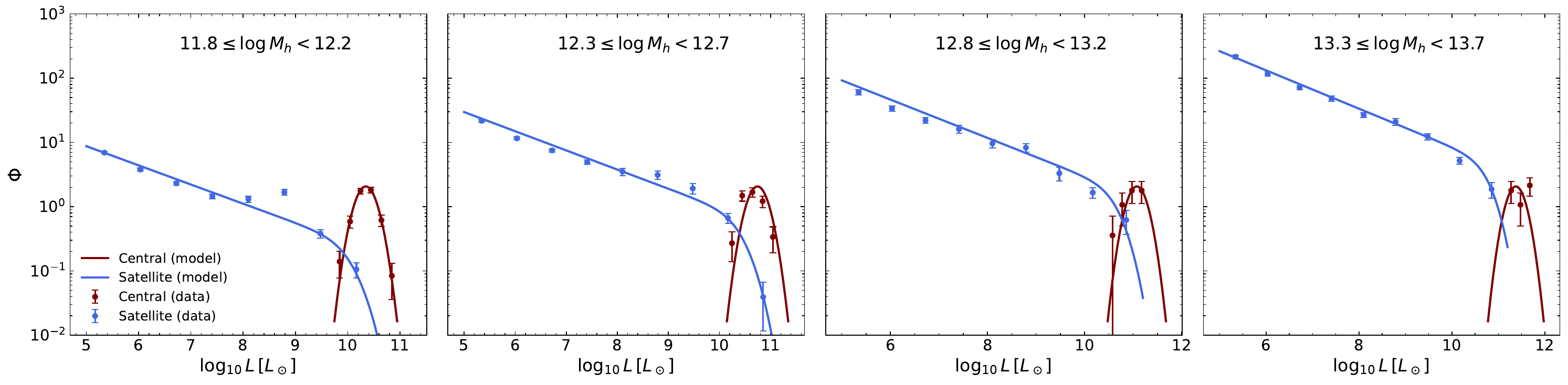}
  \caption{Comparison between the empirical binned CLFs measured from the TNG50 sample and the calibrated model predictions in four halo mass bins. Red symbols and curves correspond to the central-galaxy component, and blue symbols and curves to the satellite component. The data points show the average luminosity functions in each halo mass bin, while the solid curves show the corresponding CLF predictions from the calibrated model. }
  \label{fig:binned_clf_compare}
\end{figure*}

To further assess the self-consistency of the calibrated model, we compare the reconstructed CLFs with the empirical binned CLFs measured directly from the TNG50 sample in several halo mass bins, as shown in Figure~\ref{fig:binned_clf_compare}. In each bin, the data points represent the average differential luminosity functions of central and satellite galaxies, while the solid curves show the corresponding model predictions evaluated using the calibrated hyperparameters.

Overall, the calibrated model provides a good description of the binned CLFs over the full halo mass range considered. It also captures the systematic shift of the central luminosity peak toward higher luminosities with increasing halo mass and the corresponding increase in the normalization and bright-end extent of the satellite CLF. This agreement indicates that the calibrated relations are able not only to reproduce the global halo mass trends of the CLF parameters, as shown in Figure~\ref{fig:CLF param-hm relation}, but also to recover the luminosity distributions within individual halo mass bins.

The agreement demonstrates that the adopted CLF parameterization provides a sufficiently accurate and self-consistent description of the TNG50 data for the purpose of subsequent halo mass inference.

\section{Mass Inference and Validation}
\label{sec:mock inference}
Having calibrated the mass-dependent relations between the CLF parameters and halo mass, we can now use these relations in the reverse direction to infer the halo mass for an individual system given its observed galaxy luminosity distribution. 
The main goal is to constrain the posterior probability of halo mass given the observed luminosity information of the central and satellite galaxies within a halo.
For each halo, the probability distribution of halo mass given the observed luminosities $\bm{L}$ is written as 

\begin{equation}
  P(M_h|\bm{L})\propto P(\bm{L}|M_h,\bm{\omega}^*)P(M_h),
   \label{eq:hm inference}
 \end{equation}
where $P(\bm{L}|M_h,\bm{\omega}^*)$ is the CLF likelihood evaluated at the posterior medians of the calibrated hyperparameters, and $P(M_h)$ represents the prior on halo mass. Here we adopt a uniform prior in $\log M_h$, such that the inference is driven primarily by the luminosity information. For each halo, we jointly sample the halo mass and the latent characteristic satellite luminosity, thereby marginalizing over the latter in the halo mass posterior. 
The posterior distribution is sampled using NUTS, and we report the posterior median and the $68\%$ credible interval as the halo mass estimate and its uncertainty, respectively.
This framework enables a probabilistic estimation of individual halo masses purely from the luminosity information of their member galaxies. By utilizing calibrated conditional luminosity functions, the method captures the statistical correlation between galaxy luminosities and halo mass learned from simulation, and enables probabilistic halo mass estimates for individual systems.

\begin{figure}
  \centering
  \includegraphics[width=0.8\columnwidth]{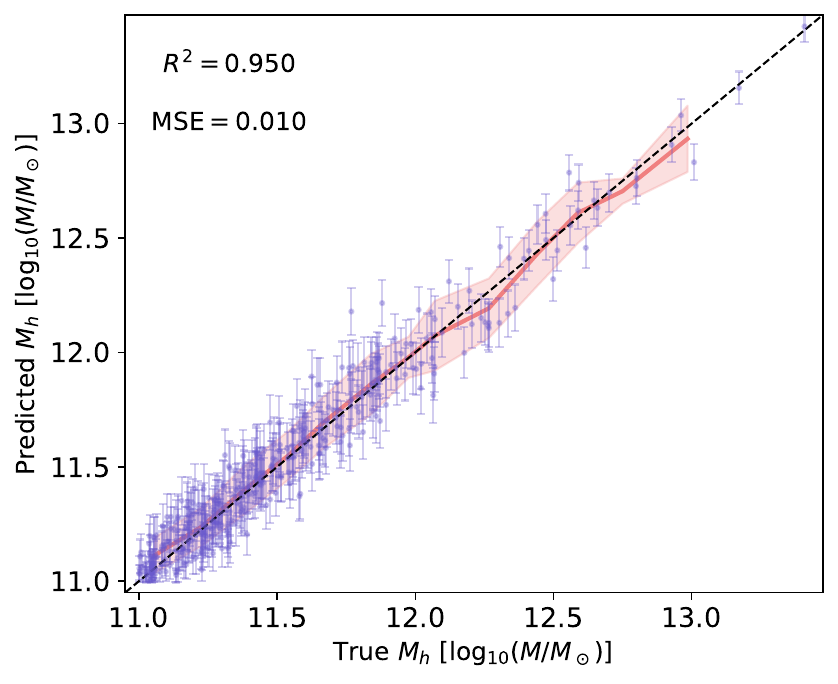}
  \caption{Model performance on the TNG50 test sample. The predicted mass of each halo is the median of its posterior distribution, and the error bars indicate the posterior standard deviation. The red line shows the mean predicted mass in bins of true mass, and the shaded region indicates the corresponding standard deviation. The diagonal dashed line represents $y=x$.} 
  \label{fig:test prediction}
\end{figure}

To validate the performance of the method, we apply the calibrated model to the held-out TNG50 test set.
The resulting comparison between inferred and true halo masses is shown in Figure~\ref{fig:test prediction}.
The inferred masses closely follow the true values over the full mass range considered.
Quantitatively, the model achieves a mean squared error of ${\rm MSE}=0.010$ and a coefficient of determination of $R^2=0.950$, demonstrating that the majority of the halo mass variation in the test sample can be recovered from the galaxy luminosity information.
The mean relation between inferred and true halo mass remains close to the one-to-one relation, with no strong systematic bias across the calibrated mass range.

At the level of individual halos, the inferred posterior uncertainties are broadly comparable to the scatter of the predictions around the one-to-one relation.
Systems with fewer satellites generally contain less information and therefore tend to yield broader halo mass constraints, as expected from the stochastic nature of the satellite population.
Overall, the test-set results demonstrate that the calibrated CLF model provides an accurate and stable probabilistic mapping from galaxy luminosity information to individual halo mass.

\section{Application to Observations}
\label{sec:application}
\subsection{Auriga halo mass inference validation}
\label{sec: apply to auriga }

The validation on the held-out TNG50 test sample demonstrates that the calibrated CLF model can recover halo mass for systems not used during training. To further explore the applicability of the framework to a real galaxy system, we subsequently apply it to the MW population. Before turning to the observational data, we first test the inference on simulated MW-like systems for which the true halo masses are known.
For this purpose, we use the high-resolution MW-like halos from the Auriga project \citep{Grand2017}.

The Auriga project consists of cosmological magnetohydrodynamical zoom-in simulations of isolated MW-mass halos evolved with the moving-mesh code \texttt{AREPO} \citep{Springel2010,Grand2017}.
We use the six halos available at the Level-3 resolution: Au-6, Au-16, Au-21, Au-23, Au-24, and Au-27. These simulations have a baryonic mass of approximately $5\times10^3\,M_\odot$ and a dark-matter particle mass of approximately $4\times10^4\,M_\odot$, providing sufficient resolution to characterize the satellite populations of MW-mass systems \citep{Grand2018}.
Previous resolution tests have shown that the Auriga satellite luminosity functions are well converged between Level 3 and Level 4 down to approximately $M_V\simeq-8$ \citep{Grand2021,Pan2023}.

For each Auriga halo, we use the $z=0$ snapshot and define the halo mass as $M_{\rm 200m}$.
Member galaxies are selected from subhalos associated with the main friends-of-friends halo and located within $R_{\rm 200m}$.
We retain systems containing stellar particles and with valid $V$-band photometry.
As in the TNG50 analysis, the brightest galaxy in the $V$ band is designated as the central galaxy, while the remaining selected galaxies are classified as satellites. For the galaxy population, we impose an absolute $V$-band magnitude threshold of $M_V\leq-8$, corresponding approximately to $\log_{10}(L_V/L_\odot) \geq 5.13$ with $M_{V,\odot}=4.83$.
This threshold lies within the luminosity range for which the Auriga satellite luminosity function has been shown to be numerically converged, and also provides a well-controlled satellite sample for comparison with the subsequent MW application.

We apply the calibrated CLF-halo mass relations to each of the six Auriga systems.
For each halo, the central luminosity, satellite abundance, and satellite luminosity distribution are jointly used to infer the posterior distribution of $M_{\rm 200m}$ following Equation~\ref{eq:hm inference}.
The inferred masses can therefore be directly compared with the true $M_{\rm 200m}$ values of the Auriga halos.

\begin{figure}
  \centering
\includegraphics[width=0.8\columnwidth]{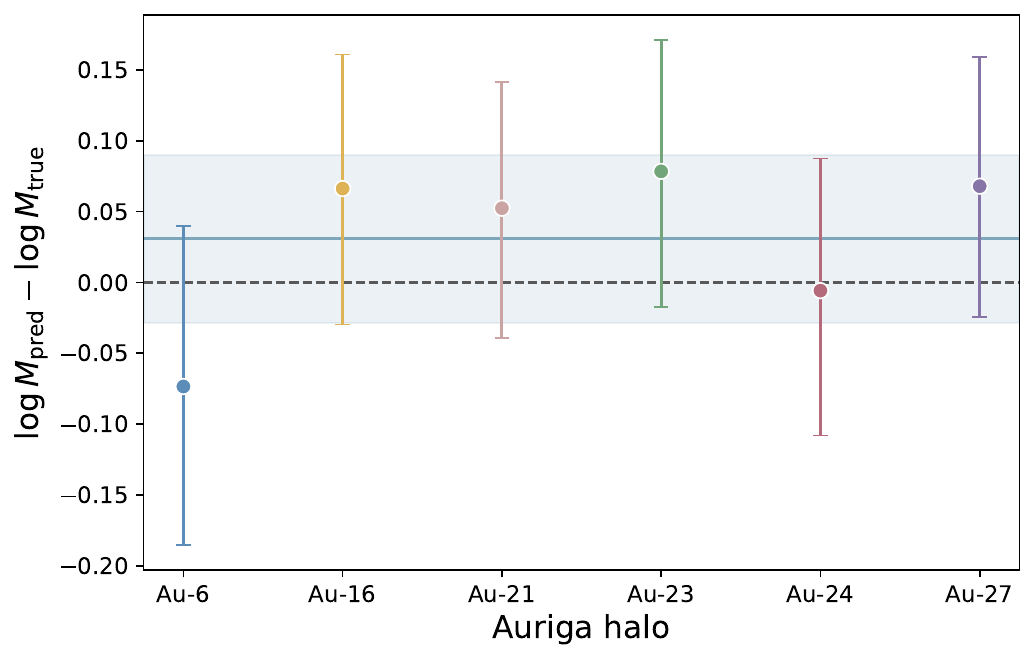}
  \caption{Halo mass inference residuals for the six high-resolution Auriga halos using the calibrated CLF model. Points show the difference between the posterior median inferred mass and the true halo mass, $\Delta\log M_{\rm 200m}=\log M_{\rm pred}-\log M_{\rm true}$, with error bars indicating the 16th--84th percentile credible intervals of the inferred masses.
The dashed horizontal line denotes zero residual, while the solid line and shaded region indicate the mean residual and the $1\sigma$ scatter of different halos, respectively. }
  \label{fig:Auriga inference}
\end{figure}

The resulting mass residuals are shown in Figure~\ref{fig:Auriga inference}.
The calibrated model recovers the Auriga halo masses with residuals within approximately $0.1$ dex for all six systems. The mean offset is $\sim0.03$ dex and the scatter is $\sim0.06$ dex.
The inferred 68\% credible intervals encompass the true halo masses for all six systems.
Although individual systems exhibit small positive or negative offsets, the mean residual indicates only a modest overall bias across these Auriga samples.
\subsection{Milky Way mass inference}
\label{sec:mw-inference}
Having tested the calibrated framework on simulated MW-like systems, we now turn to its application to the observed MW. 
We use the satellite sample adopted by \citet[hereafter Li20]{Lizhaozhou2020}, based on the MW satellite catalog compiled by \citet{Riley2019}. 
The full sample spans Galactocentric distances from 40 to 280 kpc. 
In this work, however, we restrict the observational sample used in the inference to the bright MW satellites with $M_V \leq -8$, and use only their absolute magnitudes, excluding kinematic and spatial information in order to test the luminosity-only inference framework. 
After applying this luminosity threshold, the inference sample contains $N_{\rm sat}=12$ satellites.
This luminosity cut is motivated by the fact that the bright satellite population is commonly treated as effectively complete within the inner $\sim 300$ kpc of the MW \citep{Fattahi2016,Font2021}, whereas the ultra-faint regime is much more strongly affected by survey incompleteness and selection-function uncertainties \citep{Newton2018}.
The same luminosity threshold is used when evaluating the CLF likelihood. The adopted bright-satellite sample is listed in Table~\ref{tab:bright mags} of Appendix~\ref{sec:bright stas Mv}.

In addition to the satellite population, we adopt a global MW absolute magnitude of $M_V=-21.37$ from \citet{Bland-Hawthorn2016} as the central galaxy luminosity.
The central and satellite luminosity information is then jointly incorporated into the CLF likelihood to infer the MW halo mass.

\begin{figure}
  \centering
\includegraphics[width=0.85\columnwidth]{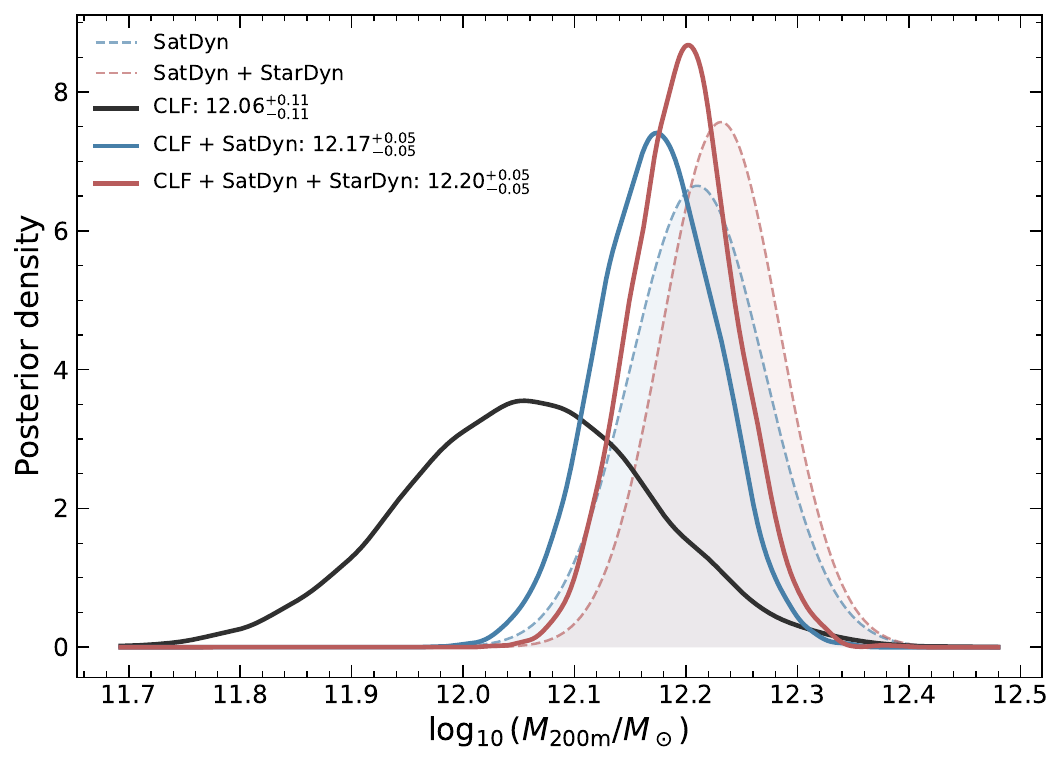}  
\caption{MW halo mass constraints from the CLF analysis and
dynamical measurements. The black solid curve shows the CLF-only
posterior obtained from the central and satellite luminosities. The blue dashed curve shows the satellite dynamical constraint (SatDyn) from \citet{Lizhaozhou2020}, and the red dashed curve shows the joint satellite and halo star dynamical constraint (SatDyn + StarDyn) from \citet{empdf26}. Both dynamical constraints are converted to the $M_{\rm 200m}$ definition adopted here. The blue and red solid curves show the corresponding posteriors after combining each dynamical constraint with the CLF likelihood. The values in the legend give the posterior medians and 16th--84th percentile credible intervals.}
  \label{fig:MW joint estimation}
\end{figure}

We apply the TNG50-calibrated CLF model jointly to the global Milky Way central luminosity and the bright satellite sample to infer the posterior distribution of the Milky Way halo mass. From the posterior shown as the black curve in Figure~\ref{fig:MW joint estimation}, we obtain $\log_{10}(M_{\rm 200m}/M_\odot)=12.06^{+0.11}_{-0.11}$,
corresponding to $M_{\rm 200m}\simeq1.15\times10^{12}\,M_\odot$. This value is broadly consistent with recent MW halo mass estimates from satellite kinematics and dynamical modeling (see \citet{Wang2020} and \citet{BB2023} for reviews). 

\subsection{Interpretation of the MW satellite luminosity distribution}
\label{sec:mw-lf-interpretation}

\begin{figure}
\centering
\includegraphics[width=0.85\columnwidth]{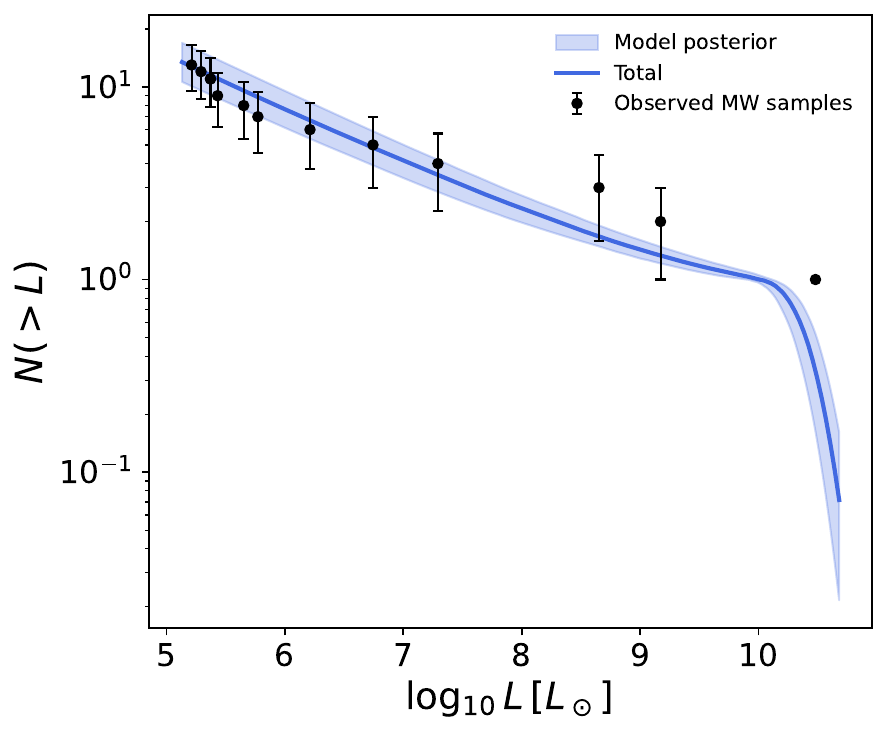}
  \caption{Observed and model-predicted cumulative luminosity functions of the MW galaxy population used in the inference. The black points show the observed cumulative counts above a given luminosity threshold, with error bars indicating the Poisson counting uncertainty, for the satellites. The blue curve and shaded band show the posterior median and 16th--84th percentile range of the expected total cumulative CLF implied by the inferred MW halo mass posterior.}
  \label{fig:MW cumulative LF}
\end{figure}

As an internal consistency check, we compare the observed cumulative luminosity distribution with the expectation from the inferred MW halo mass posterior.
The result is shown in Figure~\ref{fig:MW cumulative LF}.
The calibrated model reproduces the overall luminosity distribution reasonably well across the range probed by the central galaxy and bright satellites. At the luminosities of the Large and Small Magellanic Clouds (LMC and SMC), however, the predicted cumulative counts lie below the observations. Thus, at our inferred halo mass, the calibrated TNG50 model predicts fewer very luminous satellites than are observed in the MW. The Magellanic Clouds represent an enhancement relative to the expected bright-end abundance at this mass. This is consistent with their relatively uncommon occurrence around MW-like hosts and the likely recent accretion of the LMC \citep{Busha2011,Vasiliev2023}.

This behavior is consistent with the host-mass interpretation discussed by \citet{Wang2012} and \citet{Cautun2014}. A lower MW halo mass reduces the expected abundance of massive subhalos and alleviates the apparent shortage of observed massive satellites. It also makes companions as massive as the Magellanic Clouds less common. \citet{Cautun2014} showed that the scarcity of intermediate-$V_{\max}$ satellites favors lower host masses, while the presence of the Magellanic Clouds disfavors very low masses. Our luminosity-based result shows a similar balance. The overall galaxy luminosity distribution favors a relatively low halo mass, while the LMC and SMC lie above the expected bright-end abundance. The residual in Figure~\ref{fig:MW cumulative LF} is therefore opposite in sign to the satellite-abundance discrepancy associated with the too-big-to-fail problem~\citep{BoylanKolchin2011}. Our analysis examines this connection through satellite luminosities, complementing the internal-kinematic constraints used in those studies.

\subsection{Comparison and combination with previous works}

Our luminosity-based mass estimate is complementary to dynamical measurements based on the phase-space distribution of tracers. Methods that construct the tracer distribution function without prescribing its form avoid biases arising from an unsuitable choice of that form. \citet{Han2016oPDF,Han2016oPDFTests} developed and tested the oPDF method, which relies on the steady-state assumption for the tracers. \citet{Lizhaozhou2019} extended this approach by incorporating satellite orbit distributions from cosmological simulations. \citet{Lizhaozhou2020} used an orbital distribution from EAGLE to infer the MW halo mass from observed satellite kinematics. \citet{empdf26} instead use DESI halo stars with the emPDF method \citep{Li2025EMPDF}, a descendant of the oPDF framework. These measurements provide constraints from tracer motions that complement the luminosity information used here.

We investigate this complementarity through two joint constraints. We first combine our CLF likelihood with the satellite dynamical measurement of \citet{Lizhaozhou2020}. We then combine it with the satellite-plus-halo-star dynamical constraint of \citet{empdf26}. Assuming that the luminosity and dynamical information are approximately independent at fixed halo mass, we use each marginalized dynamical mass posterior as an informative prior for the CLF inference.

For the satellite-only case, \citet{Lizhaozhou2020} reported a Gaussian approximation to their flat-prior constraint with $\log_{10}(M_{\rm 200c}/M_\odot)=12.11\pm0.07$, $\log_{10}c_{\rm 200c}=1.04\pm0.16$, and correlation coefficient $\rho=0.48$. Converting this constraint to our $M_{\rm 200m}$ definition gives $\log_{10}(M_{\rm 200m}/M_\odot)\simeq12.21\pm0.06$. For the satellite-plus-halo-star case, we adopt the Gaussian approximation with total uncertainties from Table 3 of \citet{empdf26}. The same mass-definition conversion gives $\log_{10}(M_{\rm 200m}/M_\odot)\simeq12.23\pm0.05$.

Our CLF-only estimate is somewhat lower than both dynamical estimates, but they are broadly consistent within their uncertainties. Using the Gaussian approximations above and adding the uncertainties in quadrature, the differences are approximately $1.2\sigma$ and $1.4\sigma$, respectively. This agreement shows that the galaxy luminosities and tracer dynamics favor compatible MW halo masses despite their different observables and modeling inputs.

The joint posteriors are shown in Figure~\ref{fig:MW joint estimation}. Adding the CLF likelihood shifts both dynamical posteriors toward lower masses and modestly narrows their uncertainties. The joint constraints improve substantially on the CLF-only constraint but only modestly on the dynamical constraints, which are already more precise. The agreement and the resulting joint constraints illustrate how galaxy luminosities can complement dynamical measurements of the MW halo mass.

\section{Summary and Conclusions}
\label{sec:summary}


In this work, we present a hierarchical Bayesian framework to infer the mass of individual dark matter halos directly from the luminosity distribution of their member galaxies.
Our approach is based on the conditional luminosity function (CLF), which provides an interpretable statistical description of the galaxy–halo connection.
By explicitly parameterizing the mass dependence of CLF parameters and calibrating these relations using hydrodynamical simulations, we establish an interpretable probabilistic mapping from galaxy luminosities to halo mass.

We calibrate the framework at $z=0$ using halos from the TNG50 hydrodynamical simulation.
The central and satellite CLF components are calibrated separately, while sharing halo mass as the underlying physical variable.
The mean central luminosity, satellite abundance, and characteristic satellite luminosity are parameterized as functions of halo mass.
The intrinsic scatter of the central luminosity, $\sigma_c$, and the satellite faint-end slope, $\alpha_s$, are inferred as mass-independent free hyperparameters, while the characteristic satellite luminosity is allowed to exhibit a mass-dependent intrinsic scatter.
The recovered relations provide a good description of both the halo mass trends of the CLF parameters and the luminosity distributions measured directly from TNG50.

We validate the inverse halo mass inference on a held-out TNG50 test sample that is not used during calibration.
The inferred masses closely follow the true values over the calibrated mass range, reaching $R^2=0.950$ and ${\rm MSE}=0.010$ in $\log M_h$.
The mean inferred relation remains close to the one-to-one relation, indicating no strong global bias.
These results demonstrate that the luminosity information encoded by the CLF contains substantial information about the mass of an individual halo, despite the intrinsic stochasticity of galaxy formation and satellite occupation.

Before applying the framework to observational data, we perform an additional validation on six high-resolution MW-mass halos from the Auriga simulations.
Without recalibrating the TNG50-based CLF relations, the model recovers the Auriga halo masses with a mean residual of approximately $0.03$ dex and scatter of approximately $0.06$ dex, with the true mass lying within the inferred 68\% credible intervals for all six systems.

As a proof-of-concept application, we apply the model to the MW.
We use 12 bright satellites with $M_V \le -8$, together with the global MW central galaxy luminosity, and deliberately exclude kinematic and spatial information from the CLF likelihood.
The resulting luminosity-only constraint is
$\log_{10}(M_{\rm 200m}/M_\odot) = 12.06^{+0.11}_{-0.11}$,
corresponding to $M_{\rm 200m}\simeq1.15\times10^{12}\,M_\odot$.

The cumulative luminosity distribution predicted from the inferred posterior broadly reproduces that of the observed MW galaxy population, although deviations remain in the satellite population, particularly toward the bright end. Such differences are not unexpected for an individual halo realization, since the CLF describes a population-level distribution and the MW contains only a few bright satellites. The underpredicted abundance at the luminosities of the Magellanic Clouds is consistent with the rarity of such pairs around MW-like hosts \citep{Busha2011} and may reflect the MW's accretion history, including the likely recent infall of the LMC \citep{Vasiliev2023}.

An important feature of the present approach is that its constraint is derived from galaxy luminosity information independently of satellite dynamics.
This makes the CLF posterior naturally complementary to mass measurements based on phase-space information.
We combine the CLF likelihood separately with the satellite-only dynamical constraint of \citet{Lizhaozhou2020} and the joint satellite and halo-star dynamical constraint of \citet{empdf26}. We convert each constraint to $M_{\rm 200m}$ before using its mass posterior as an informative prior.
The joint inferences reduce the halo mass uncertainties to approximately $0.05$ dex.
The improvement in precision is modest
relative to the dynamical constraints alone but substantial relative to the CLF-only constraint. This reflects the fact that the dynamical constraints are already relatively tighter, while also demonstrating that the luminosity information can be incorporated as a complementary constraint under the adopted conditional independence assumption.

The main strength of our approach lies in its interpretability and flexibility. Unlike purely data-driven machine learning methods, the CLF-based framework provides an explicit statistical model linking galaxy populations to halo mass, allowing parameter degeneracies and sources of uncertainty to be identified and propagated.
Our results also highlight the constraining power of galaxy luminosity information alone, even without kinematic data.
We fit the central and satellite CLFs separately and obtain accurate mass predictions with a small set of parameters. This choice emphasizes that even with very few free CLF parameters the method can already provide tight constraints. The framework also allows the central and satellite components to be fitted jointly or described with more flexible functional forms. The likelihood can also be extended without changing the basic inference structure, for example by introducing external constraints from independent observables.

Several extensions of this work remain to be explored. The inferred mass scale is tied to the hydrodynamical simulations used for calibration, and a broader comparison among simulations with different galaxy-formation models will be required to quantify this systematic uncertainty more fully. Although the application to Auriga provides an encouraging cross-simulation validation, the CLF relations have not been directly calibrated or validated against observations. Potential discrepancies between the simulated and observed galaxy--halo connections may introduce additional systematic uncertainties in the inferred MW mass. Calibrating the framework directly with observational data would be a valuable next step, but it would require careful treatment of uncertainties and potential biases in observational halo mass estimates. The present analysis also adopts a sharp luminosity threshold and focuses on samples that are approximately complete above that limit. A natural extension is to include fainter satellites and properly incorporate an explicit observational selection function into the CLF likelihood, allowing incomplete samples with spatially or luminosity-dependent completeness to be modeled directly. For ultra-faint dwarf galaxies (UFDs), however, semi-analytical modeling approaches are often required to track their evolutions after their parent subhalos are disrupted below the resolution limit \citep[e.g.][]{Sadhu2026,Santos-Santos2026}. Based on these model predictions, it has been pointed out that many UFDs are still missing from the current MW satellite census \citep[e.g.][]{Santos-Santos2026}.

For the MW, the global central luminosity is itself an indirect observable and may introduce additional systematic uncertainty.
More generally, uncertainties in membership assignment, photometry, and halo boundary definitions should be propagated when applying the method to external galaxy systems. Future improvements could include iterative schemes to infer and refine member galaxies. The framework can also be extended to incorporate additional galaxy properties for more refined modeling, such as subdividing central and satellite CLFs by galaxy color to capture environment dependent trends. Furthermore, joint constraints with kinematic information, beyond simple independent posterior combination, could be pursued by modeling the physical correlations between luminosity distributions and kinematics. 

The same framework can be extended beyond the MW to other individual galaxy groups for which sufficiently complete member luminosity samples are available.
Ongoing and forthcoming wide-field imaging and spectroscopic surveys will provide increasingly uniform satellite and group catalogs, making it possible to test the method over a wider range of halo masses and environments.
Such applications will provide both an independent route to individual halo mass inference and a new way to test the galaxy--halo connection encoded by hydrodynamical simulations.


\section*{Data availability}

The analysis code and machine-readable data underlying the figures will be made available on Zenodo at
\url{https://doi.org/10.5281/zenodo.25087484}.

\section*{Acknowledgements}
This work was supported by NSFC (12595312), the National Key R\&D Program of China (2023YFA1607800, 2023YFA1607801), China Manned Space Program (CMS-CSST-2025-A04) and the Office of Science and Technology, Shanghai Municipal Government (grant Nos. 24DX1400100, ZJ2023-ZD-001).
The computations were performed on the GRAVITY supercomputer at the Department of Astronomy, Shanghai Jiao Tong University.

\software{\textsc{PyMC}\citep{pymc2023},
\textsc{ArviZ} \citep{arviz_2019},
\textsc{corner} \citep{corner},
\textsc{scikit-learn} \citep{scikit-learn}, 
\textsc{jupyter} \citep{jupyter},
\textsc{numpy} \citep{numpy},
\textsc{pandas} \citep{pandas},
\textsc{matplotlib}
\citep{matplotlib},
\textsc{h5py} \citep{h5py},
\textsc{scipy} \citep{Scipy}}



\appendix

\section{Bright Milky Way satellite sample}
\label{sec:bright stas Mv}
As described in Section~\ref{sec:mw-inference}, although we start from the 28-satellite compilation adopted by \citet{Lizhaozhou2020}, the MW inference in this work is performed using only the bright subsample with $M_V \leq -8$.
This cut is adopted to restrict the analysis to a regime that is more plausibly complete and less affected by observational selection uncertainties. 
Table~\ref{tab:bright mags} lists the absolute magnitudes of the bright MW satellites used in the luminosity-only halo mass inference.
\begin{table*}
\begin{center}
\centering
\caption{Absolute magnitudes of the bright MW satellites ($M_V \le -8$) used in this work}
\label{tab:bright mags}

\begin{tabular}[c]{l*{6}{c}}
\hline
Satellite & $M_V$ & Satellite & $M_V$ & Satellite & $M_V$ \\
          & (mag) &           & (mag) &           & (mag) \\
\hline
Canes Venatici I & -8.6  & Fornax    & -13.4  & Sextans   & -9.3  \\
Carina I         & -8.6  & Leo I     & -12.03 & Sculptor  & -10.7 \\
Crater II        & -8.2  & Leo II    & -9.6   & Ursa Minor & -8.4 \\
Draco I          & -8.75 & LMC       & -18.1  & SMC       & -16.8 \\
\hline
\end{tabular}
\end{center}
\end{table*}

\bibliography{ref}{}
\bibliographystyle{AAS_temp/aasjournalv7.1}

\end{document}